\documentclass[trackchanges]{aastex701}

\usepackage{amsmath}

\newenvironment{aaslandscapetable}{%
  \begin{longrotatetable}%
  \ifPDFTeX
    \pdfpageattr{/Rotate 90}%
  \else\ifLuaTeX
    \pdfvariable pageattr{/Rotate 90}%
  \else
    \AddToHook{shipout/background}[aas-table-rotate]{%
    }%
  \fi\fi
}{%
  \end{longrotatetable}%
  \ifXeTeX
    \RemoveFromHook{shipout/background}[aas-table-rotate]%
  \fi
}

\begin{document}

\title{A Gaia DR4 Search for Massive Unseen Compact Companions in SDSS-V Hot-Star Targets}

\author[]{Dejian Liu}
\affiliation{College of Mathematics and Physics, China Three Gorges University, Yichang 443000, People’s Republic of China;}
\affiliation{Purple Mountain Observatory, Chinese Academy of Sciences, Nanjing 210008,People’s Republic of China;}
\affiliation{Center for Astronomy and Space Sciences, China Three Gorges University, Yichang 443000, People’s Republic of China;}
\email[]{}

\author[]{Linyu Liu}
\affiliation{College of Mathematics and Physics, China Three Gorges University, Yichang 443000, People’s Republic of China;}
\affiliation{Center for Astronomy and Space Sciences, China Three Gorges University, Yichang 443000, People’s Republic of China;}
\email[]{}

\author[]{Kangteng Chang}
\affiliation{College of Mathematics and Physics, China Three Gorges University, Yichang 443000, People’s Republic of China;}
\affiliation{Purple Mountain Observatory, Chinese Academy of Sciences, Nanjing 210008,People’s Republic of China;}
\affiliation{Center for Astronomy and Space Sciences, China Three Gorges University, Yichang 443000, People’s Republic of China;}
\email[]{}

\author[]{Yao Huang}
\affiliation{College of Mathematics and Physics, China Three Gorges University, Yichang 443000, People’s Republic of China;}
\affiliation{Center for Astronomy and Space Sciences, China Three Gorges University, Yichang 443000, People’s Republic of China;}
\email[]{}

\author[]{Yingjie Li}
\affiliation{Purple Mountain Observatory, Chinese Academy of Sciences, Nanjing 210008,People’s Republic of China;}
\affiliation{University of Science and Technology of China, Jinzhai Road, Hefei 230026, People’s Republic of China;}
\email[]{}

\author[]{Xianjin Shen}
\affiliation{Purple Mountain Observatory, Chinese Academy of Sciences, Nanjing 210008,People’s Republic of China;}
\affiliation{University of Science and Technology of China, Jinzhai Road, Hefei 230026, People’s Republic of China;}
\email[]{}

\author[]{Zehao Lin}
\affiliation{Purple Mountain Observatory, Chinese Academy of Sciences, Nanjing 210008,People’s Republic of China;}
\email[]{}

\author[]{Jingjing Li}
\affiliation{Purple Mountain Observatory, Chinese Academy of Sciences, Nanjing 210008,People’s Republic of China;}
\affiliation{University of Science and Technology of China, Jinzhai Road, Hefei 230026, People’s Republic of China;}
\email[]{}

\author[]{Ye Xu}
\altaffiliation{Corresponding Author}
\affiliation{Purple Mountain Observatory, Chinese Academy of Sciences, Nanjing 210008,People’s Republic of China;}
\affiliation{University of Science and Technology of China, Jinzhai Road, Hefei 230026, People’s Republic of China;}
\affiliation{Xinjiang Astronomical Observatory, Chinese Academy of Sciences, Urumqi, Xinjiang, 830011, People's Republic of China}
\email[show]{xuye@pmo.ac.cn}

\begin{abstract}

Binaries containing a massive star and a black hole (BH) provide observational constraints on the formation and evolution of compact binary. We search all 149\,714 entries in the SDSS-V DR20 hot-star target catalog for massive, unseen compact companions. Joint fits to Gaia DR4 epoch along-scan astrometry and radial velocities (RVs) yield 23\,335 joint orbital solutions. After applying orbital quality cuts and inspecting individual sources, we retain 56 candidates with estimated companion masses above $2.5~{\rm M_\odot}$. We compare the RVs predicted by the joint Gaia orbits with available ground-based measurements and identify six high-priority systems, each with a geometric lower limit on the companion mass exceeding $5~{\rm M_\odot}$. We designate these six systems as high-priority BH candidates.

\end{abstract}



\section{Introduction} \label{sect:intro}

Massive stars in binaries often undergo mass transfer before core collapse, altering the component masses and orbital properties \citep{Sana+2012,Marchant+2024}. If one component collapses to form a black hole (BH) and the system remains bound, the resulting binary can contain a BH and a massive stellar companion. The component masses and orbital periods of these systems provide clues to their mass transfer histories \citep{Langer+2020}, while their orbital eccentricities and systemic velocities constrain mass ejection and natal kicks at BH formation \citep{Vigna+2024}. Building an observational sample of these systems can help determine which massive binaries survive core collapse and how they subsequently evolve.

X-ray searches for stellar-mass BH binaries primarily detect systems in which accretion products bright X-rays emission \citep{Corral+2016}. The discovery of VFTS~243 in the Large Magellanic Cloud demonstrates that multi-epoch spectroscopy can also reveal X-ray-quiet BH binaries with massive stellar companions \citep{Shenar+2022}. For a single-lined spectroscopic orbit, the inferred companion mass depends on the mass of the visible star and the orbital inclination. Rapidly rotating luminous companions can have broad, shallow spectral lines that are difficult to detect, as illustrated by LB-1 and HR~6819 \citep{Casares+2014,Shenar+2020,Frost+2022}.

Gaia epoch astrometry \citep{Gaia+2016,GaiaDR4+2026} can constrain the photocenter orbits of unresolved binaries. When the visible star dominates the system flux, the photocenter orbit and the mass of that star provide an estimate of the companion mass. Jointly fitting the astrometry and radial velocities (RVs) can further constrain the orbital parameters and companion mass \citep[e.g.,][]{El-Badry+2023a,El-Badry+2023b,GaiaBH3+2024,Liu+2026,Li+2026}. The epoch observations from Gaia~DR4 \citep{GaiaDR4+2026} extend dynamical searches for dormant BHs to larger stellar samples. \citet{GaiaDR4BH+2026} reported 26 high-confidence dormant BH binary candidates, 23 of which were newly identified. Their selection required the lower limit on the dark companion mass to exceed twice the mass of the visible star, thereby excluding massive star--BH binaries with comparable component masses. Using the third edition of the Alma Luminous Stars catalog \citep[ALS~III,][]{Pantaleoni+2025} as the parent sample, \citet{Janssens+2026a} selected 23 candidate OB star--BH binaries by applying the astrometric mass-ratio function (AMRF) and assumed primary masses. In a follow-up study, \citep{Janssens+2026b} estimated individual primary masses for nine of these systems and jointly fit Gaia epoch astrmetry and RVs to refine the constraints on their companion masses.

The ALS~III catalog lacks individual stellar mass estimates \citep{Pantaleoni+2025}. To estimate companion masses during candidate selection, we adopt the full SDSS-V~DR20 \citep{Kollmeier+2026} hot-star target catalog, released by \citet{Rix+2026}, as our parent sample. The catalog provides stellar parameters and initial masses for individual stars derived from uniform joint fits to BOSS spectra \citep{Smee+2013}, Gaia~DR3 XP spectrophotometry, and parallaxes \citep{GaiaDR3+2023,GaiaDR3XP+2023}. We cross-match all 149\,714 targets with Gaia~DR4 and jointly fit along-scan (AL) astrometry and RVs for targets with sufficient epoch coverage. Companion masses are inferred from the orbital solutions using the SDSS-V mass estimates for the visible stars. For representative systems, we test the predicted RV curves against available ground-based measurements. Time-series photometry is used to check the candidates for variability.

\section{Data and Methods} \label{sec:data}

\subsection{Parent Sample and Gaia Epoch Observations}

We cross-match all 149\,714 entries in the catalog released by \citet{Rix+2026} with Gaia~DR4 using the \texttt{dr3\_neighbourhood} table, yielding 149\,095 unique, reliable counterparts. For these sources, we retrieve Gaia DR4 epoch AL astrometry and RVs and quantify observational coverage by the number of transits in each data set. The AL analysis uses valid CCD measurements included in the Gaia global astrometric solution \citep{GaiaDR4Ast+2026}. For the RV analysis, we retain valid single-template epoch velocities \citep{Blomme+2026} after excluding measurements flagged as velocity outliers. If more than one RV measurement passes these cuts for a given transit, we retain the measurement with the smallest formal uncertainty.

Joint orbital fits require at least 20 AL transits, at least 12 valid RV transits, and a positive parallax in the reference five-parameter astrometric solution. Both AL and RV epochs are expressed in Barycentric Coordinate Time (TCB), with J2017.5 as the reference epoch. Of the 24\,271 sources initially selected for RV fitting, six are excluded because the two-template data provide valid RVs for both components. We obtain AL-only and RV-only solutions for each of the remaining 24\,265 sources and joint AL and RV solutions for 23\,335 of them.

\subsection{Joint Orbits and Companion Masses}

We adopt the Keplerian model used for Gaia BH3\footnote{\url{https://www.cosmos.esa.int/web/gaia/gaia-bhthree}} \citep{GaiaBH3+2024} and perform AL-only, RV-only, and joint AL+RV fits. The period search spans 0.2--10\,000 days. Initial periods are drawn from peaks in the corresponding periodograms and, when available, from Gaia non-single-star (NSS) solutions. For each source and data combination, we retain the solution with the highest likelihood across all initializations. The single-star model describes the AL data with five astrometric parameters for position, proper motion, and parallax, and the RV data with a constant systemic velocity. For each data combination, we fit the single-star and binary models to the same observations and compare them using the difference in the Bayesian information criterion (BIC), $\Delta \rm BIC = BIC_{single} - BIC_{binary}$. Larger values of $\Delta \rm BIC$ indicate stronger relative support for the binary orbital model.

We assume that the visible primary dominates the system flux and both the photocenter motion and the measured RVs trace its orbit. The joint AL+RV fit yields the orbit period $P$, eccentricity $e$, primary RV semiamplitude $K_1$, and orbital inclination $i$. The spectroscopic mass function relates these parameters to the component masses \citep{GaiaDR3Hid+2023},
\begin{equation}
f_{\rm RV} = \frac{P K_1^3}{2\pi G}(1-e^2)^{3/2}
     = \frac{M_2^3\sin^3 i}{(M_1+M_2)^2}.
\label{eq:massfunction}
\end{equation}
where $G$ is the gravitational constant and $M_1$ and $M_2$ are the masses of the primary and companion, respectively.

For each system, we attempt 1\,000 residual resamples to estimate the uncertainty in the companion mass. In each resample, we independently assign each Gaia transit a sign of $+1$ or $-1$ with equal probability and apply that sign to all residuals from the transit. We add the perturbed residuals to the model predictions at the corresponding epochs and refit the joint orbital model to the resulting simulated observations. For each successful refit, we draw $M_1$ based on the the primary mass estimate and its uncertainty and solve Equation~\ref{eq:massfunction} for $M_2$ using the refitted orbit parameters. The 16th and 84th percentiles of the resulting $M_2$ distribution define the lower and upper uncertainty bounds, respectively.

\subsection{Candidate Screening and Grading}
\label{sect:grade}
Using the catalog flags of \citet{Rix+2026}, we screen the primary-star parameters and exclude targets with problematic BOSS spectral fits, targets classified as cool-star contaminants, and possible members of the Magellanic Clouds. The remaining systems are evaluated based on fit quality, agreement among the orbital solutions, and observational coverage.

\begin{itemize}
    \item \textbf{Fit quality.} The cuts require $0 < \chi_{\mathrm{Joint}}^{2} \leq 3$ for the joint fit and $0 < \chi^{2} \leq 5$ for each of the AL-only and RV-only fits. Each of the three fits must converge from at least two sets of initial parameters.
    \item \textbf{Orbital consistency.} The AL-only and RV-only periods may each differ by up to 10\% from the joint-fit period. The value of $K_1$ from the joint fit must agree with the RV-only value to within 25\%. The inclination cut requires a joint-fit folded inclination of at least $20^\circ$ and agreement with the AL-only folded inclination to within $20^\circ$, where $i_{\mathrm{fold}} = \min(i, 180^\circ - i)$.
    \item \textbf{Observational coverage.} When the observations are folded on the joint-fit period, the maximum allowed phase gap is 0.40 cycles in each of the AL and RV data sets.
\end{itemize}

Initial candidate selection requires $M_2 > 2.5~{\rm M_\odot}$, followed by a cut of $\Delta\mathrm{BIC} \geq 10$ for each of the three fits. Grade~A systems pass all screening criteria and have no warnings in either AL-only or RV-only fits. Grade~B systems pass all the criteria and have a warning in at least one those fits (e.g., widely separated periods with similar likelihoods, a period or eccentricity near a search boundary, or an invalid covariance estimate). Grade~C systems fail at least one screening criterion. For each candidate that passes both cuts, we check for alternative orbital periods and examine the orbital inclination, RV semiamplitude, and available time-series observations.

\subsection{Testing Gaia Orbits with Ground-based Measurements}
For targets with ground-based RV measurements, we test the joint Gaia AL+RV solutions against independent observations from APOGEE \citep{Wilson+2019}, HERMES \citep{Raskin+2011}, LAMOST \citep{Cui+2012,Luo+2015}, and SDSS-V/BOSS \citep{Smee+2013,Kollmeier+2026}. The predicted RVs are evaluated at the epochs of the ground-based measurements.

The photometric analysis includes $G$, $G_{\rm BP}$, and $G_{\rm RP}$ measurements as well as available time-series photometry from ZTF \citep{Masci+2019}, ASAS-SN \citep{Kochanek+2017}, OGLE \citep{Udalski+2015}, TESS \citep{Ricker+2015}, and NEOWISE \citep{Mainzer+2014}. To search for dimming near predicted conjunctions, we fold the light curves on the period from the joint orbital fit. For comparison we consult the Gaia variability Specific Object
Studies (SOS) results and NSS eclipsing-binary solutions.

\section{Results and Discussion}
\subsection{Component Masses and Three-dimensional Orbits}

Of the 23\,335 sources with joint orbital solutions and companion mass estimate, 547 passed the initial screening based on the \citet{Rix+2026} catalog flags (Section~\ref{sect:grade}). The \texttt{Mass\_fit} value from the catalog of \citet{Rix+2026} serves as a proxy for the present-day primary mass $M_1$. We solve Equation~\eqref{eq:massfunction} for the companion mass $M_2$ using the adopted $M_{1}$ and the relevant parameters from the joint orbit. The final sample comprises 56 compact companion candidates, including 26 Grade~A, 5 Grade~B, and 25 Grade~C systems.

\begin{figure}
    \centering
    \includegraphics[width=0.5\linewidth]{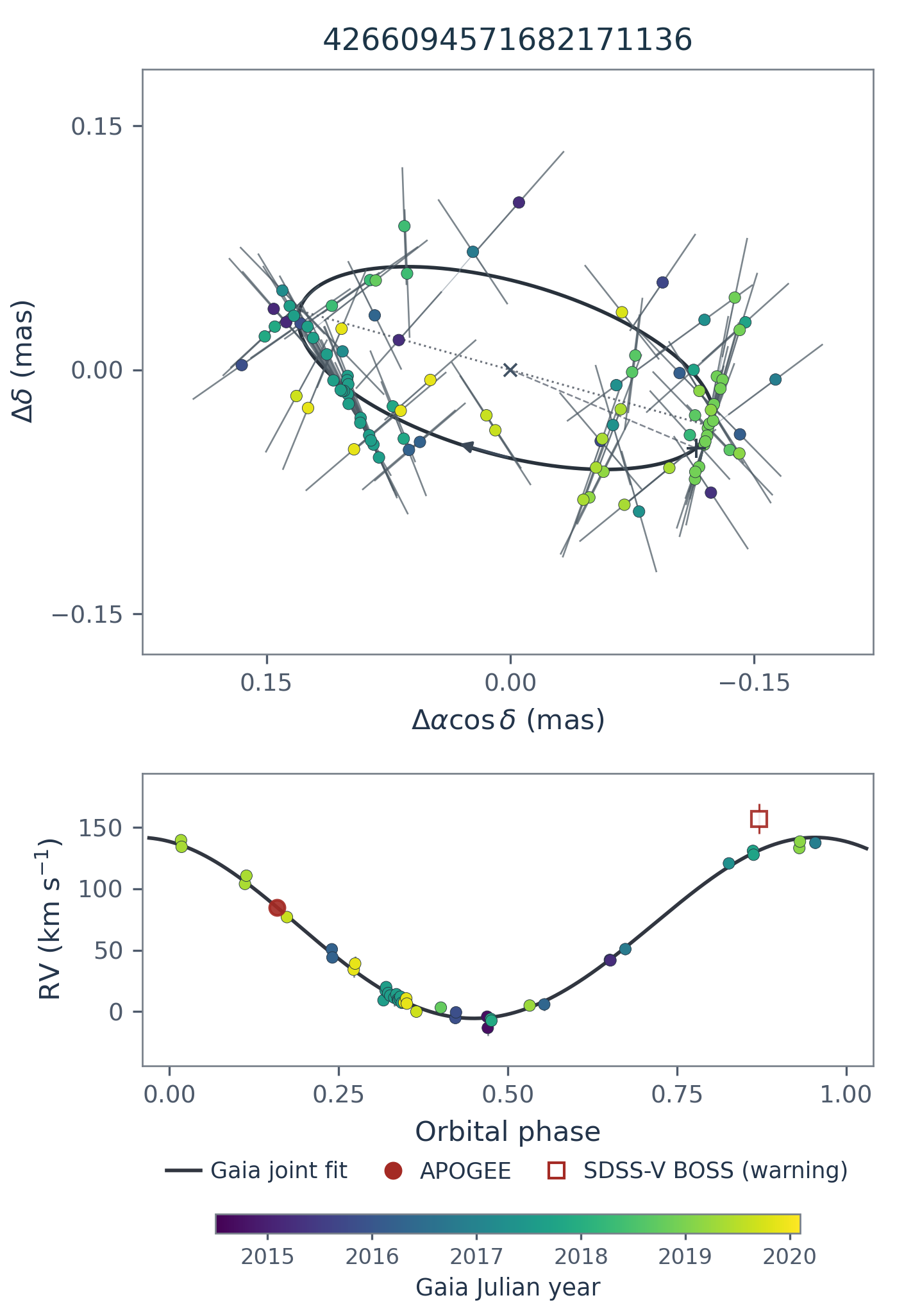}
    \caption{Astrometric orbits and RV curves for Gaia DR4 4266094571682171136 from joint fits to Gaia astrometry and RVs. The upper panels show the sky-projected photocenter orbits, with color dots indicating the epoch time. The lower panels show the RV measurements folded on the joint-fit orbital periods. Filled red circles mark APOGEE RVs, and open red squares indicate SDSS-V BOSS RVs with a quality warning. The ground-based RVs are shown solely for independent comparison.}
    \label{fig:fit_curve_1}
\end{figure}

Figure~\ref{fig:fit_curve_1} shows the asrtrometric orbital and RV curve from the joint AL+RV fit for the Grade~A source Gaia~DR4 4266094571682171136. The fit uses only Gaia data, and the available ground-based RV measurements are overplotted as an independent check on the predicted velocities. The supplementary material includes additional fit plots.

Table~\ref{tab:compact_candidates} lists the orbital parameters and mass estimates for all 56 candidates. The Gaia NSS tables \texttt{nss\_two\_body\_orbit} and \texttt{nss\_two\_body\_orbit\_supp} provide two-body solutions for 40 systems (23 Grade~A, 3 Grade~B, and 14 Grade~C). Our sample has no overlap with the 26 high-confidence BH candidates reported by  \citet{GaiaDR4BH+2026}. Of the 23 candidates reported by \citet{Janssens+2026a}, only Gaia DR4 5864832479081358592 (HD~116420) appears in our sample. They report an astrometric period of 1514.1~d for this source, and our joint-fit AL+RV fit yields a period of 1526.0 days.

\begin{figure}
    \centering
    \includegraphics[width=0.45\linewidth]{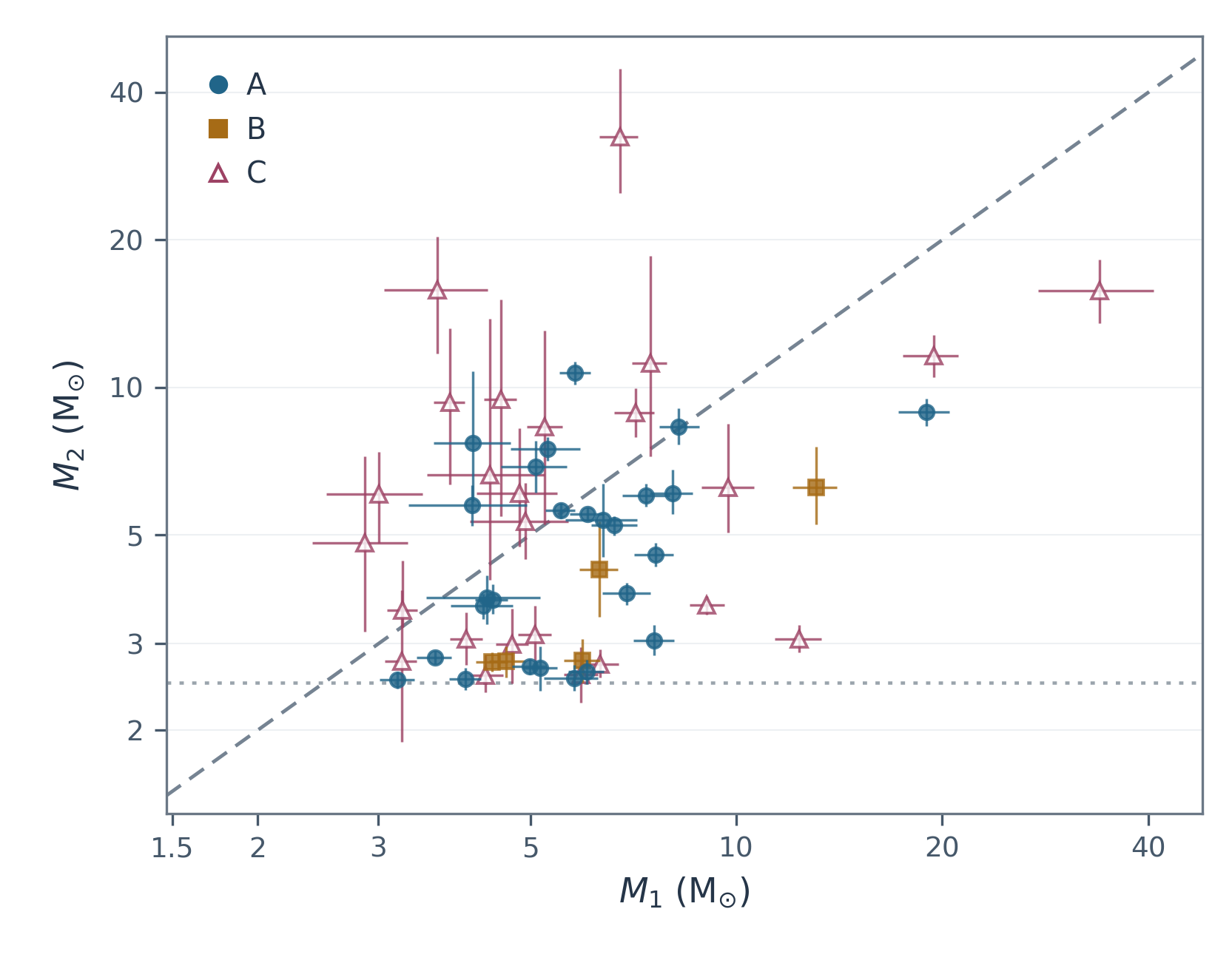}
    \includegraphics[width=0.45\linewidth]{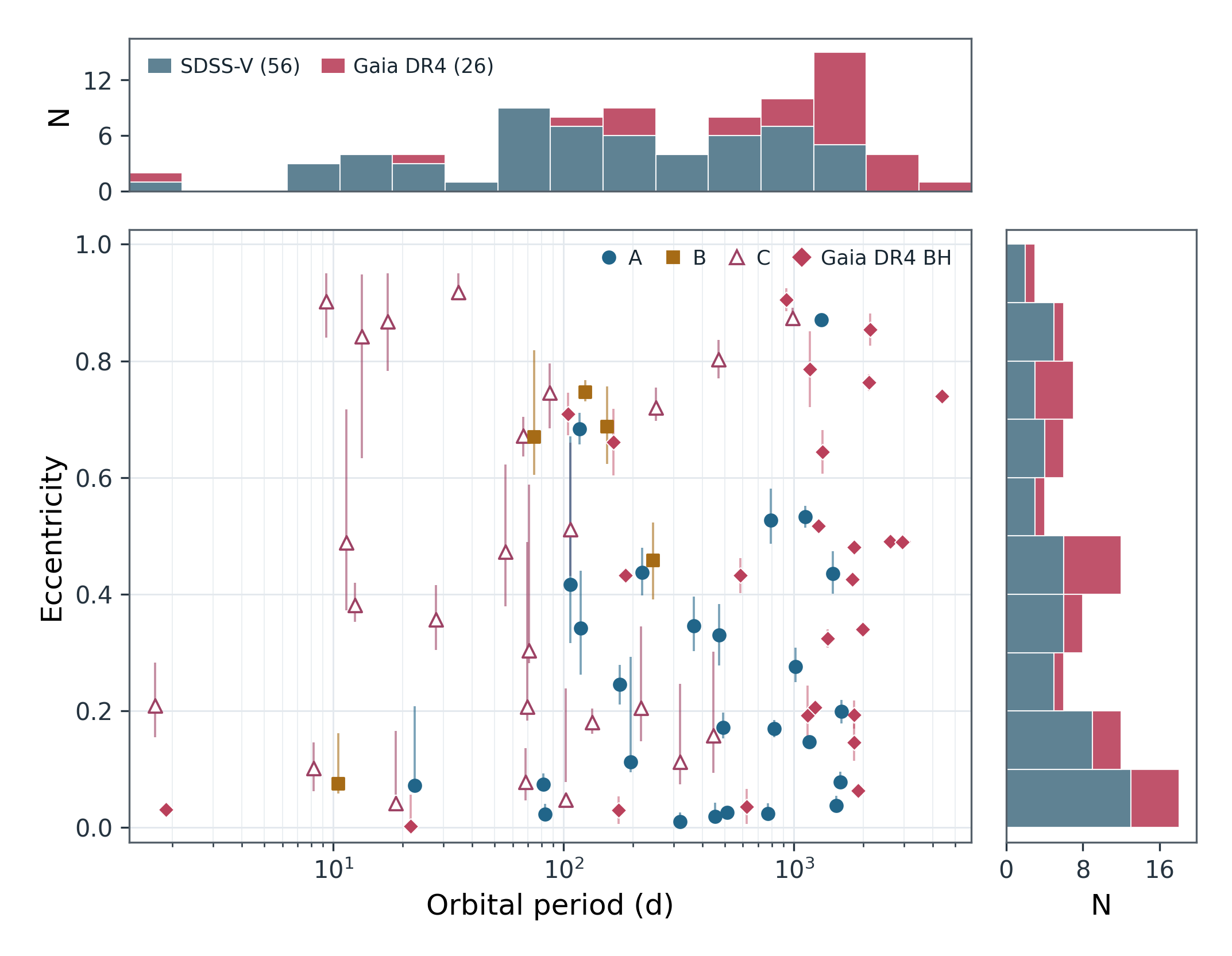}
    \caption{\textit{Left}: Primary versus companion masses. The horizontal dotted line marks the $2.5~{\rm M_{\odot}}$ selection threshold. The dashed line indicates $M_{2} = M_{1}$. Filled blue circles, filled orange squares, and open red triangles denote Grades~A, B, and C, respectively. \textit{Right}: Orbital period versus eccentricity. Red diamonds mark Gaia BHs, and the other symbols represent our candidates. The top and right histograms show the period and eccentricity distributions, respectively, with our candidates in blue-gray and the Gaia BHs in red.}
    \label{fig:sample}
\end{figure}

The left panel of Figure~\ref{fig:sample} compares the primary mass $M_{1}$ and companion $M_2$. The median fitted companion mass is $4.69~{\rm M_\odot}$. The mass ratio $q=M_2/M_1$ have a median of 0.78 and an interquartile range of 0.55--1.21. The corresponding medians for Grade~A, B, and C systems are 0.79, 0.59, and 0.92, respectively.  19 of 56 candidates have $q>1$, with fractions of 7/26, 0/5, and 12/25 for Grade~A, B, and C systems, respectively. 

The right panel of Figure~\ref{fig:sample} shows orbital period versus the eccentricity. The joint-fit orbital periods of our 56 candidates range from 1.69 to 1603.17 days, with a median of 143.71 days. Eight systems have periods longer than 1000 days. The 26 high-confidence Gaia DR4 BH candidates reported by \citet{GaiaDR4BH+2026} have a median period 1305.1~d, and 17 have period longer than 1000~d. For $P \leq 1000~\rm{d}$, the median period is 112.0~d for our 48 candidates and 172.8~d for the nine Gaia BHs. Within this period range, the 23 Grade~A and Grade~B systems in our sample have a of 195.5~d. The median-period is sensitive to the adopted period range and fit-quality cuts. Given the different observational requirements and selection criteria, we use these statistics to characterize the period coverage of the two selected samples.

\begin{aaslandscapetable}
\renewcommand{\tablename}{Table}
\begin{deluxetable}{rclrrrrrrrrl}
\tabletypesize{\fontsize{8}{9}\selectfont}
\tablewidth{0pt}
\setlength{\tabcolsep}{2pt}
\setlength{\LTpre}{0pt}
\renewcommand{\arraystretch}{1.0}
\tablecaption{Joint orbital solutions and masses for 56 compact companion candidates
\label{tab:compact_candidates}}
\tablehead{
  \colhead{Rank} & \colhead{Grade} & \colhead{Gaia DR4 source ID} &
  \colhead{$P$} & \colhead{$\varpi_{\mathrm{fit}}$} & \colhead{$a_0$} &
  \colhead{$i$} & \colhead{$e$} & \colhead{$K_1$} &
  \colhead{$M_1$} & \colhead{$M_2$} & \colhead{NSS solution type} \\
  \colhead{} & \colhead{} & \colhead{} &
  \colhead{(d)} & \colhead{(mas)} & \colhead{(mas)} &
  \colhead{(deg)} & \colhead{} & \colhead{($\mathrm{km\,s^{-1}}$)} &
  \colhead{($\rm M_\odot$)} & \colhead{($\rm M_\odot$)} & \colhead{}
}
\startdata
1 & A & 4266094571682171136 & $82.813^{+0.025}_{-0.025}$ & $0.215$ & $0.132$ & $113.75$ & $0.023\pm 0.011$ & $73.66$ & $5.81\pm 0.30$ & $10.67^{+0.60}_{-0.54}$ & \texttt{SB1} \\
2 & A & 2061342138964571136 & $116.966^{+0.032}_{-0.032}$ & $0.503$ & $0.228$ & $76.25$ & $0.684\pm 0.014$ & $56.08$ & $18.83\pm 1.64$ & $8.86^{+0.62}_{-0.53}$ & \texttt{AstroSpectroSB1} \\
3 & A & 511413129008132096 & $1015.2^{+3.1}_{-3.1}$ & $0.145$ & $0.367$ & $36.07$ & $0.276\pm 0.020$ & $16.64$ & $8.27\pm 0.54$ & $8.35^{+0.73}_{-0.70}$ & \texttt{AstroSpectroSB1} \\
4 & A & 3033552722779458304 & $1118.4^{+2.7}_{-2.7}$ & $0.277$ & $0.801$ & $55.05$ & $0.533\pm 0.017$ & $27.23$ & $5.31\pm 0.62$ & $7.51^{+0.42}_{-0.43}$ & \texttt{AstroSpectroSB1} \\
5 & A & 5541251257807418368 & $195.46^{+0.62}_{-0.62}$ & $0.123$ & $0.114$ & $127.67$ & $0.112\pm 0.065$ & $41.17$ & $4.15\pm 0.56$ & $7.05^{+3.72}_{-1.20}$ & \nodata \\
6 & A & 464432307125045888 & $790.7^{+2.1}_{-2.1}$ & $0.243$ & $0.531$ & $85.54$ & $0.527\pm 0.022$ & $35.22$ & $5.07\pm 0.57$ & $6.78^{+1.02}_{-0.68}$ & \texttt{AstroSpectroSB1} \\
7 & A & 3113993440139145216 & $772.6^{+2.2}_{-2.2}$ & $0.195$ & $0.334$ & $144.83$ & $0.024\pm 0.011$ & $13.86$ & $8.10\pm 0.58$ & $6.07^{+0.72}_{-0.56}$ & \texttt{AstroSpectroSB1} \\
8 & A & 5864832479081358592 & $1526.0^{+5.9}_{-5.9}$ & $0.188$ & $0.521$ & $46.33$ & $0.0376\pm 0.0066$ & $14.28$ & $7.41\pm 0.61$ & $6.03^{+0.33}_{-0.32}$ & \texttt{AstroSpectroSB1} \\
9 & A & 3113203642894208128 & $81.689^{+0.022}_{-0.022}$ & $0.336$ & $0.154$ & $97.57$ & $0.0742\pm 0.0095$ & $60.72$ & $4.14\pm 0.83$ & $5.73^{+0.60}_{-0.50}$ & \texttt{SB1} \\
10 & A & 1825588115591405312 & $455.41^{+0.70}_{-0.70}$ & $0.258$ & $0.336$ & $38.08$ & $0.019\pm 0.014$ & $19.18$ & $5.55\pm 0.29$ & $5.61^{+0.20}_{-0.20}$ & \texttt{AstroSpectroSB1} \\
11 & A & 526430915958431616 & $513.28^{+0.29}_{-0.29}$ & $0.557$ & $0.754$ & $112.64$ & $0.0261\pm 0.0033$ & $26.46$ & $6.05\pm 0.34$ & $5.51^{+0.18}_{-0.16}$ & \texttt{AstroSpectroSB1} \\
12 & A & 446552289550329984 & $319.10^{+0.26}_{-0.26}$ & $0.306$ & $0.281$ & $89.70$ & $0.010\pm 0.011$ & $31.31$ & $6.64\pm 0.51$ & $5.23^{+0.24}_{-0.24}$ & \texttt{Orbital}, \texttt{SB1} \\
13 & A & 2017649123104170496 & $106.709^{+0.063}_{-0.063}$ & $0.230$ & $0.097$ & $84.60$ & $0.417\pm 0.048$ & $47.24$ & $6.40\pm 0.76$ & $4.82^{+1.56}_{-0.31}$ & \nodata \\
14 & A & 442258696644633856 & $1593^{+11}_{-11}$ & $0.325$ & $0.748$ & $144.50$ & $0.079\pm 0.014$ & $9.15$ & $7.60\pm 0.52$ & $4.56^{+0.26}_{-0.25}$ & \texttt{AstroSpectroSB1} \\
15 & A & 5868319648857734144 & $1603^{+15}_{-15}$ & $0.236$ & $0.495$ & $66.06$ & $0.199\pm 0.015$ & $13.26$ & $6.93\pm 0.56$ & $3.80^{+0.20}_{-0.20}$ & \texttt{AstroSpectroSB1} \\
16 & A & 5964912260720942976 & $367.67^{+0.69}_{-0.69}$ & $0.567$ & $0.524$ & $70.21$ & $0.346\pm 0.027$ & $27.40$ & $4.29\pm 0.83$ & $3.66^{+0.47}_{-0.38}$ & \nodata \\
17 & A & 2173203359593086080 & $118.22^{+0.12}_{-0.12}$ & $0.411$ & $0.176$ & $117.33$ & $0.342\pm 0.041$ & $37.15$ & $4.40\pm 0.24$ & $3.63^{+0.33}_{-0.19}$ & \texttt{Orbital}, \texttt{SB1} \\
18 & A & 531656619844910720 & $1313.3^{+6.2}_{-6.2}$ & $1.075$ & $2.287$ & $98.41$ & $0.8706\pm 0.0076$ & $35.44$ & $4.26\pm 0.46$ & $3.58^{+0.22}_{-0.21}$ & \shortstack[l]{\texttt{AstroSpectroSB1}\\\texttt{EclipsingBinary}} \\
19 & A & 5350803852343094016 & $1472^{+13}_{-13}$ & $0.192$ & $0.307$ & $125.09$ & $0.436\pm 0.027$ & $10.72$ & $7.61\pm 0.54$ & $3.05^{+0.22}_{-0.21}$ & \texttt{AstroSpectroSB1} \\
20 & A & 1970585253744018432 & $1166.3^{+1.2}_{-1.2}$ & $1.619$ & $2.852$ & $26.30$ & $0.1467\pm 0.0050$ & $7.36$ & $3.63\pm 0.21$ & $2.81^{+0.09}_{-0.09}$ & \texttt{Orbital}, \texttt{SB1} \\
21 & A & 3035387292287307520 & $818.56^{+0.84}_{-0.84}$ & $2.460$ & $2.921$ & $109.49$ & $0.169\pm 0.011$ & $15.09$ & $4.98\pm 0.28$ & $2.70^{+0.10}_{-0.10}$ & \texttt{Orbital} \\
22 & A & 3331657366176246656 & $490.9^{+1.5}_{-1.5}$ & $0.254$ & $0.192$ & $145.27$ & $0.172\pm 0.026$ & $9.70$ & $6.04\pm 0.37$ & $2.62^{+0.16}_{-0.14}$ & \texttt{AstroSpectroSB1} \\
23 & A & 5940484136074973696 & $22.548^{+0.014}_{-0.014}$ & $0.634$ & $0.066$ & $59.40$ & $0.073\pm 0.076$ & $43.28$ & $5.16\pm 0.31$ & $2.61^{+0.35}_{-0.21}$ & \texttt{SB1} \\
24 & A & 506174441445176192 & $473.3^{+1.2}_{-1.2}$ & $0.459$ & $0.338$ & $94.12$ & $0.330\pm 0.044$ & $17.91$ & $5.78\pm 0.54$ & $2.55^{+0.17}_{-0.15}$ & \texttt{Orbital}, \texttt{SB1} \\
25 & A & 547326722122120192 & $219.20^{+0.14}_{-0.14}$ & $1.078$ & $0.555$ & $112.78$ & $0.437\pm 0.023$ & $26.20$ & $4.02\pm 0.21$ & $2.54^{+0.14}_{-0.12}$ & \texttt{Orbital} \\
26 & A & 2068013357021223040 & $175.56^{+0.14}_{-0.14}$ & $0.865$ & $0.419$ & $75.67$ & $0.245\pm 0.026$ & $29.97$ & $3.19\pm 0.17$ & $2.52^{+0.11}_{-0.09}$ & \texttt{Orbital}, \texttt{SB1} \\
\hline
27 & B & 2067978546312956288 & $10.50195^{+0.00095}_{-0.00095}$ & $0.729$ & $0.059$ & $139.32$ & $0.075\pm 0.030$ & $55.23$ & $13.06\pm 0.93$ & $6.26^{+1.32}_{-0.99}$ & \texttt{SB1} \\
28 & B & 4104189869561306752 & $74.562^{+0.065}_{-0.065}$ & $0.590$ & $0.175$ & $51.59$ & $0.670\pm 0.052$ & $45.55$ & $6.31\pm 0.40$ & $4.06^{+1.27}_{-0.65}$ & \nodata \\
29 & B & 5545952838246484480 & $154.31^{+0.29}_{-0.29}$ & $0.554$ & $0.203$ & $63.79$ & $0.688\pm 0.068$ & $31.90$ & $5.94\pm 0.37$ & $2.75^{+0.32}_{-0.25}$ & \nodata \\
30 & B & 430149358471896704 & $244.18^{+0.52}_{-0.52}$ & $0.273$ & $0.151$ & $126.63$ & $0.458\pm 0.065$ & $22.26$ & $4.63\pm 0.30$ & $2.74^{+0.22}_{-0.18}$ & \texttt{Orbital} \\
31 & B & 3129134746043549184 & $123.922^{+0.057}_{-0.057}$ & $1.101$ & $0.396$ & $95.03$ & $0.7461\pm 0.0084$ & $47.26$ & $4.39\pm 0.24$ & $2.74^{+0.15}_{-0.11}$ & \texttt{SB1} \\
\hline
32 & C & 5598971971826695296 & $13.2890^{+0.0012}_{-0.0012}$ & $0.160$ & $0.042$ & $90.00$ & $0.842\pm 0.023$ & $401.20$ & $6.74\pm 0.42$ & $23.29^{+21.42}_{+1.68}$ & \nodata \\
33 & C & 4258157472064445568 & $251.90^{+0.11}_{-0.11}$ & $0.269$ & $0.241$ & $85.63$ & $0.7195\pm 0.0075$ & $55.58$ & $34.13\pm 6.19$ & $15.51^{+2.75}_{-1.96}$ & \nodata \\
34 & C & 3331965877969012736 & $55.833^{+0.015}_{-0.015}$ & $0.180$ & $0.104$ & $64.56$ & $0.472\pm 0.016$ & $115.57$ & $3.69\pm 0.65$ & $13.47^{+6.81}_{-1.73}$ & \nodata \\
35 & C & 2068142755799441536 & $27.8380^{+0.0042}_{-0.0042}$ & $0.591$ & $0.124$ & $106.63$ & $0.356\pm 0.025$ & $83.96$ & $19.37\pm 1.79$ & $11.46^{+1.35}_{-0.96}$ & \nodata \\
36 & C & 2027710788371686272 & $101.808^{+0.096}_{-0.096}$ & $0.208$ & $0.122$ & $55.37$ & $0.048\pm 0.038$ & $51.38$ & $7.12\pm 0.47$ & $8.57^{+1.41}_{-0.65}$ & \nodata \\
37 & C & 5352078461198163712 & $1.685729^{+0.000024}_{-0.000024}$ & $0.687$ & $0.029$ & $161.66$ & $0.209\pm 0.061$ & $87.85$ & $4.54\pm 0.25$ & $8.42^{+6.72}_{-2.96}$ & \texttt{Eclipsing\allowbreak{}SpectroSB1} \\
38 & C & 2031742530066752256 & $9.2822^{+0.0012}_{-0.0012}$ & $0.466$ & $0.061$ & $112.88$ & $0.902\pm 0.049$ & $328.45$ & $3.81\pm 0.20$ & $7.78^{+5.43}_{-1.44}$ & \nodata \\
39 & C & 5864072888331044608 & $17.2536^{+0.0040}_{-0.0040}$ & $0.301$ & $0.053$ & $31.29$ & $0.868\pm 0.039$ & $116.47$ & $5.26\pm 0.31$ & $7.33^{+5.73}_{-2.07}$ & \nodata \\
40 & C & 5338119263407643392 & $11.37300^{+0.00072}_{-0.00072}$ & $0.187$ & $0.022$ & $57.07$ & $0.489\pm 0.020$ & $106.35$ & $7.49\pm 0.46$ & $6.92^{+11.65}_{+0.31}$ & \nodata \\
41 & C & 4044209105142912000 & $320.0^{+2.7}_{-2.7}$ & $0.085$ & $0.102$ & $160.23$ & $0.112\pm 0.084$ & $13.84$ & $4.38\pm 0.90$ & $6.36^{+7.45}_{-2.31}$ & \nodata \\
42 & C & 2019921371271341824 & $106.97^{+0.17}_{-0.17}$ & $0.184$ & $0.078$ & $144.08$ & $0.511\pm 0.057$ & $29.51$ & $9.75\pm 0.85$ & $6.08^{+2.36}_{-1.02}$ & \nodata \\
43 & C & 5547622412293786880 & $446.4^{+3.2}_{-3.2}$ & $0.061$ & $0.084$ & $35.43$ & $0.158\pm 0.057$ & $19.88$ & $4.81\pm 0.62$ & $5.91^{+2.34}_{-1.17}$ & \texttt{SB1} \\
44 & C & 5541329082619822592 & $68.241^{+0.030}_{-0.030}$ & $0.232$ & $0.103$ & $25.26$ & $0.079\pm 0.037$ & $30.26$ & $3.01\pm 0.48$ & $5.78^{+1.62}_{-0.97}$ & \texttt{SB1} \\
45 & C & 4262515764417066496 & $216.89^{+0.76}_{-0.76}$ & $0.145$ & $0.113$ & $166.15$ & $0.205\pm 0.071$ & $9.59$ & $4.94\pm 0.78$ & $5.18^{+1.21}_{-0.71}$ & \texttt{SB1} \\
46 & C & 5329552452925617920 & $18.6058^{+0.0026}_{-0.0026}$ & $0.239$ & $0.039$ & $36.61$ & $0.042\pm 0.023$ & $56.54$ & $2.84\pm 0.46$ & $4.42^{+2.82}_{-1.25}$ & \texttt{SB1} \\
47 & C & 4152320338211583872 & $133.106^{+0.014}_{-0.014}$ & $0.592$ & $0.199$ & $89.04$ & $0.1805\pm 0.0030$ & $27.96$ & $9.06\pm 0.52$ & $3.58^{+0.17}_{-0.14}$ & \nodata \\
48 & C & 2012872741514234240 & $34.8295^{+0.0079}_{-0.0079}$ & $0.466$ & $0.093$ & $126.35$ & $0.918\pm 0.024$ & $126.01$ & $3.26\pm 0.17$ & $3.35^{+1.09}_{-0.10}$ & \texttt{Orbital} \\
49 & C & 3327648546781005696 & $986.6^{+5.8}_{-5.8}$ & $0.822$ & $0.785$ & $82.51$ & $0.873\pm 0.014$ & $21.44$ & $12.30\pm 0.96$ & $3.04^{+0.24}_{-0.16}$ & \texttt{Orbital\allowbreak{}Poorly\allowbreak{}Constrained} \\
50 & C & 3343885344226980352 & $471.4^{+2.9}_{-2.9}$ & $0.617$ & $0.602$ & $91.17$ & $0.803\pm 0.031$ & $37.79$ & $4.03\pm 0.22$ & $3.03^{+0.44}_{-0.32}$ & \texttt{Orbital} \\
51 & C & 466430910027373568 & $70.470^{+0.076}_{-0.076}$ & $0.521$ & $0.124$ & $72.02$ & $0.304\pm 0.061$ & $36.58$ & $5.08\pm 0.29$ & $2.82^{+0.77}_{-0.11}$ & \texttt{Orbital} \\
52 & C & 507905072746716800 & $66.601^{+0.026}_{-0.026}$ & $0.788$ & $0.159$ & $118.98$ & $0.672\pm 0.032$ & $38.88$ & $6.34\pm 0.40$ & $2.73^{+0.20}_{-0.16}$ & \texttt{AstroSpectroSB1} \\
53 & C & 513239727061855872 & $69.606^{+0.064}_{-0.064}$ & $0.309$ & $0.073$ & $94.09$ & $0.207\pm 0.038$ & $37.37$ & $4.72\pm 0.26$ & $2.69^{+0.84}_{-0.20}$ & \texttt{Orbital} \\
54 & C & 5241342522016636032 & $12.40068^{+0.00077}_{-0.00077}$ & $1.334$ & $0.087$ & $130.11$ & $0.381\pm 0.018$ & $47.12$ & $5.93\pm 0.34$ & $2.58^{+0.37}_{-0.31}$ & \texttt{SB1} \\
55 & C & 2001162328514529792 & $8.19616^{+0.00047}_{-0.00047}$ & $0.394$ & $0.025$ & $145.40$ & $0.102\pm 0.030$ & $47.94$ & $3.23\pm 0.17$ & $2.57^{+1.29}_{-0.68}$ & \texttt{SB1} \\
56 & C & 5310836776481010688 & $86.966^{+0.056}_{-0.056}$ & $0.446$ & $0.121$ & $34.11$ & $0.746\pm 0.045$ & $28.59$ & $4.31\pm 0.24$ & $2.55^{+0.29}_{-0.16}$ & \texttt{Orbital} \\
\enddata
\tablecomments{Sources are ordered by fit grade and by decreasing $M_2$ within each grade. $\varpi_{\mathrm{fit}}$ and $a_0$ are the fitted parallax and the angular semimajor axis of the photocenter orbit. Uncertainties in $P$ and $e$ are local formal $1\sigma$ errors. The primary mass $M_1$ is from SDSS-V. The superscript and subscript on $M_2$ are the signed offsets of the 84th and 16th bootstrap percentiles from the point estimate, respectively. An ellipsis in the NSS column indicates no matching solution in either of the Gaia DR4 NSS two-body orbit tables.}
\end{deluxetable}
\end{aaslandscapetable}

\subsection{High-priority BH Candidates}
12 of the 26 Grade~A candidates have estimated companion masses above $5~{\rm M_{\odot}}$. To obtain the geometric lower bound on the companion mass, $M_{2, \min}$, we solve Equation~\eqref{eq:massfunction} at $i=90^\circ$, holding fixed spectroscopic mass function $f_{\rm RV}$ from the joint fit and the adopted primary mass $M_1$. The six systems have $M_{2,\min} > 5~{\rm M_\odot}$ are designated high-priority BH candidates. Their Gaia~DR4 source IDs are 4266094571682171136, 2061342138964571136, 3033552722779458304, 464432307125045888, 3113203642894208128, and 446552289550329984, with $M_{2,\min}$ values of $9.16$, $8.54$, $5.49$, $6.74$, $5.64$, and $5.23~{\rm M_\odot}$, respectively.

\begin{figure}[htbp]
    \centering
    \includegraphics[width=0.95\linewidth]{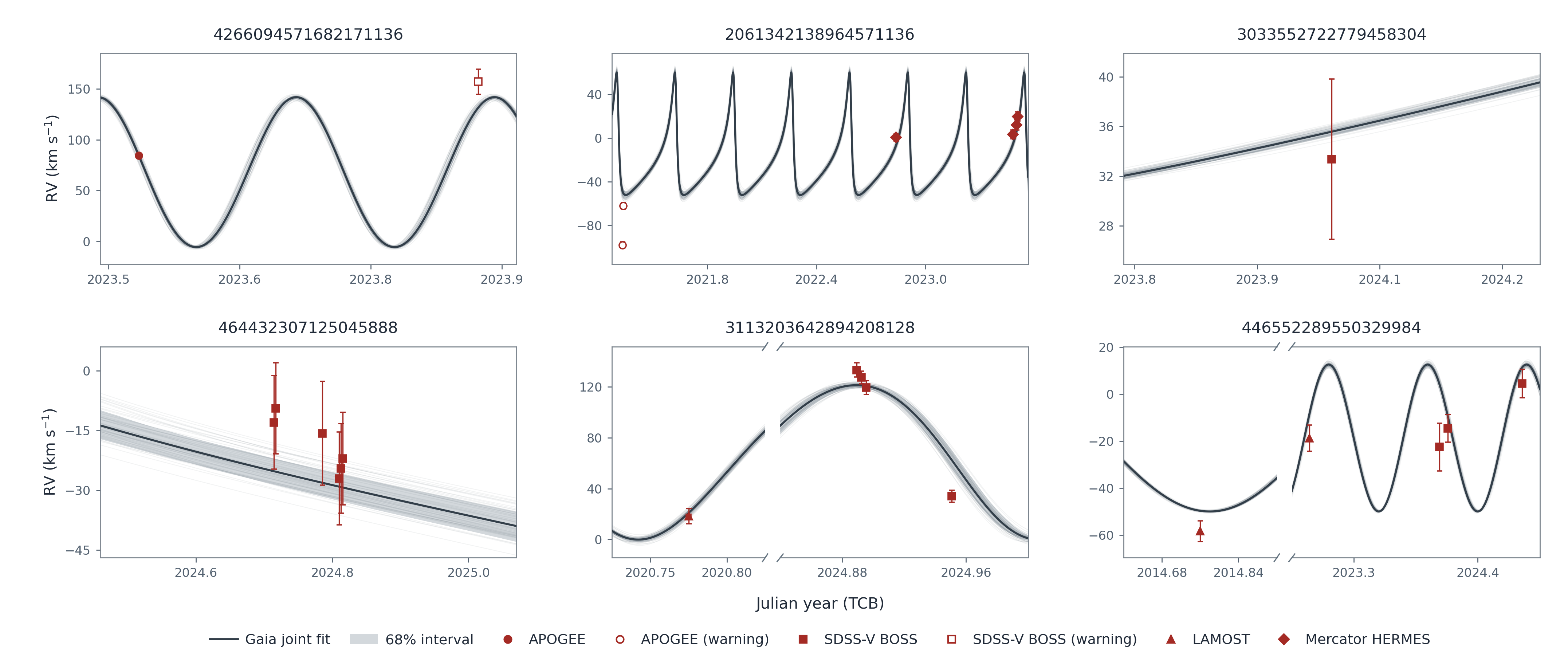}
    \caption{Ground-based RVs and joint Gaia orbits predictions for the six high-priority candidates. Dark solid curves show RVs predicted by joint fits to Gaia AL and RVs. Thin gray curves show predictions from refits with residuals resampled by Gaia transit, and the shaded bands enclose the central 68\% of the predictions at each epoch. Red symbols show ground-based RVs used solely for independent comparison. Symbol shape identifies the instrument, and open symbols indicate epochs flagged for review. The horizontal axis gives time in TCB Julian years, with breaks marking long gaps ground-based observations.}
    \label{fig:al_ground_rv}
\end{figure}

For the high-priority six candidate, the ground-based RVs provide an independent test of the joint Gaia orbits. We evaluate the predicted RVs at the epochs of the ground-based observations, using the systemic velocities from the joint Gaia solutions. In Figure~\ref{fig:al_ground_rv}, solid curves show the RV predictions from the joint Gaia solutions, and gray bands show the pointwise central 68\% intervals obtained by resampling Gaia transits. Open symbols mark measurements with quality warnings. The unflagged ground-based RVs generally agree with the predictions, and the multi-epoch measurements broadly track the predicted velocity variations. Phase coverage of ground-based RVs remains limited for some sources, and offsets between instruments may affect the comparison. Some BOSS velocities for Gaia~DR4 3113203642894208128 depart substantially from the orbital prediction. This source is a known Type~II Cepheid \citep{Soszynski+2020}, and pulsations may contribute to the observed velocity offsets.

\subsection{Multi-epoch Photometric Variability and Orbital Periods}
\label{sec:eclipse_review}

\begin{figure}
    \centering
    \includegraphics[width=1\linewidth]{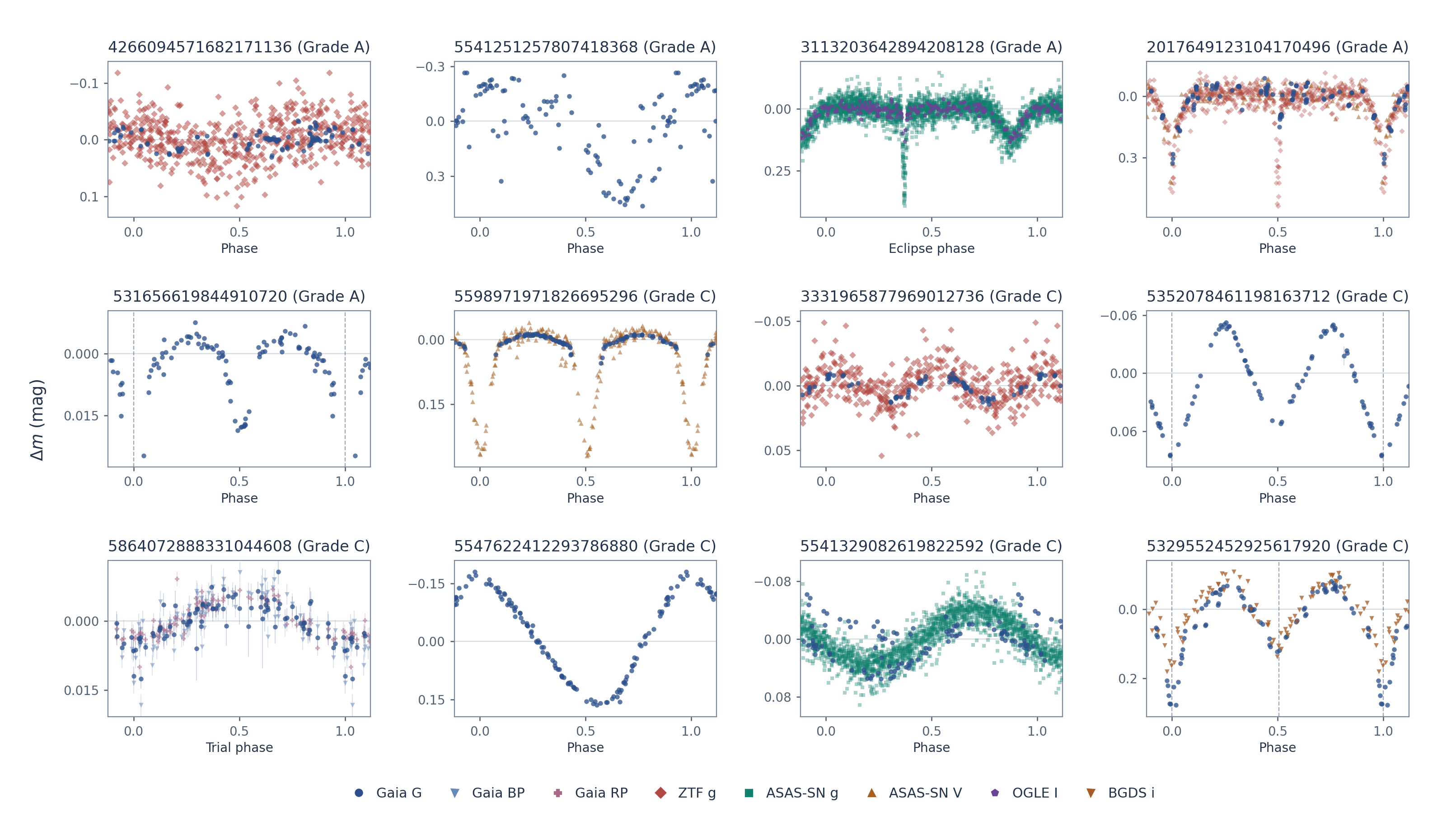}
    \caption{Phase-folded Light curves of 12 sources with periodic photometric variability. Each panel lists the Gaia~DR4 source ID and orbit-fit grade. Colors and symbols identify the surveys. Relative magnitudes $\Delta m$ are obtained by subtracting the median of each magnitude within each passband and photometric zero-point group. Where shown, vertical dashed lines mark the eclipse phases reported in the Gaia catalog.}
    \label{fig:variable_fold}
\end{figure}

\begin{figure}
    \centering
    \includegraphics[width=1\linewidth]{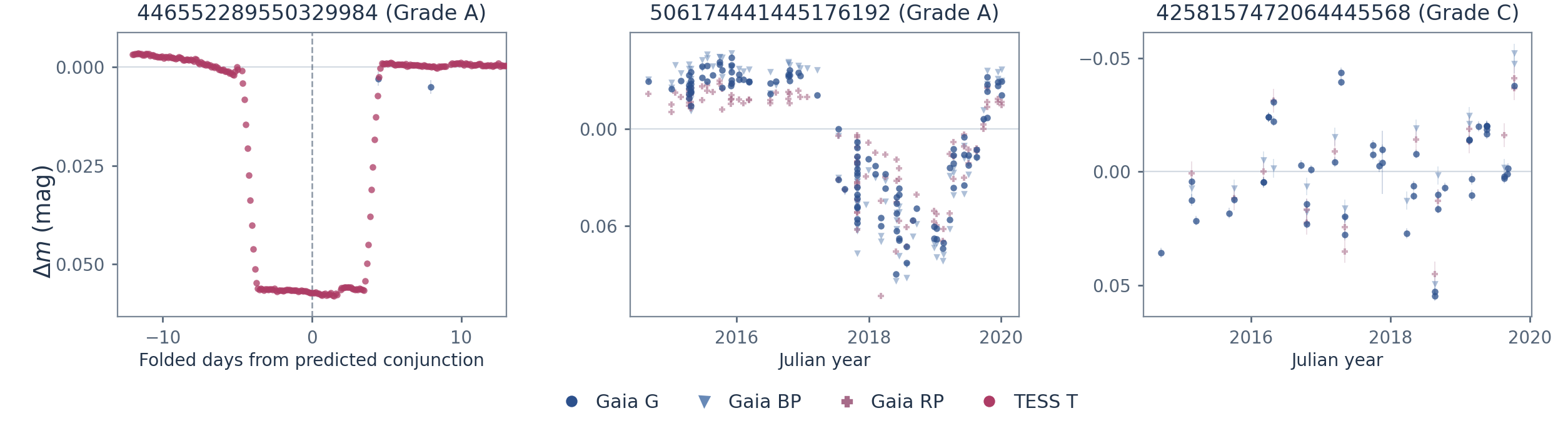}
    \caption{Light curves of three variable candidates without independently determined photometric periods.}
    \label{fig:variable}
\end{figure}

For the 56 candidates listed in Table~\ref{tab:compact_candidates}, we examined Gaia~DR4 epoch photometry in $G$, $G_{\rm BP}$, and $G_{\rm RP}$, together with available ground-based and infrared photometry. The results were cross-checked against the Gaia SOS variability products and the NSS two-body solutions. 15 systems show evidence of variability, including seven Grade~A and eight Grade~C systems. Four have Gaia SOS eclipsing solutions, and two of these systems also have NSS eclipsing solutions. Tablexx lists the information of these variable sources. Figures~\ref{fig:variable_fold} shows the phase-folded light curves of 12 systems. For the remaining three systems, Figures~\ref{fig:variable} shows observations near conjunction or time-series photometry. 

Five of the 12 systems with phase-folded light curves have photometric periods within 0.31\% of their joint-fit orbital periods. In one other system, the photometric period is close to half the joint-fit orbital period. The light curves of the remaining six systems were folded on periods shorter than 15.5\% of their joint-fit orbital periods ($P_{\mathrm{fold}}/P_{\mathrm{joint}} < 0.155$).

The available photometry shows evidence of variability in three of the six high-priority BH candidates, with nondetections for the other three. Gaia~DR4 4266094571682171136 has a photometric period of 41.403~d, close to half its joint-fit orbital period and consistent with two cycles of brightness modulation per orbit. Gaia~DR4 3113203642894208128 is a Type~II Cepheid \citep{Soszynski+2020}. Removing its 3.83~d pulsation signal reveals eclipses recurring every 81.640~d, close to the joint-fit orbital period of 81.689~d. Gaia~DR4 446552289550329984 shows a single recorded dimming event in TESS light curve, and its photometric period remains undetermined.

\section{Summary}
Starting with all 149\,714 entries in the SDSS-V DR20 hot-star target catalog, we obtained 23\,335 joint orbital solutions from Gaia~DR4 epoch AL astrometry and RVs. The final sample contains 56 compact companion candidates with estimated masses above $2.5~{\rm M_\odot}$ (26 Grade~A, 5 Grade~B, and 25 Grade~C). Gaia NSS two-body orbital solutions are available for 40 candidates. The joint-fit periods span 1.69--1\,603.17~d (median 143.71~d), with eight systems having periods longer than 1\,000~d. The median companion mass is $4.69~{\rm M_\odot}$, and the median mass ratio is 0.78 (interquartile range 0.55--1.21). 15 candidates show evidence of photometric variability. Six Grade~A systems with geometric lower bounds on companion mass above $5~{\rm M_\odot}$ are designated high-priority BH candidates. Their unflagged ground-based RVs generally agree with predictions from the joint Gaia orbits.

\begin{acknowledgments}
This work was supported by NSFC grants 12503071, 12403077, 12403041, and 11933011, the National Key R\&D Program of China (grant 2024YFA1611504), the Xinjiang Talent Development Fund (grant XJRC-2025-KJ-YJ-CXPT-180), and the Key Laboratory for Radio Astronomy. 

This work has made use of data from the European Space Agency (ESA) mission \emph{Gaia} (\url{www.cosmos.esa.int/gaia}), processed by the Gaia Data Processing and Analysis Consortium (DPAC, \url{www.cosmos.esa.int/web/gaia/dpac/consortium}). 

This work made use of the data from LAMOST (Large Sky Area Multi-Object Fiber Spectroscopic Telescope, also known as the Guoshoujing Telescope) (\url{https://cstr.cn/31118.02.LAMOST}). LAMOST is a Chinese national mega-science facility, operated by National Astronomical Observatories, Chinese Academy of Sciences.

SDSS is managed by the Astrophysical Research Consortium for the Participating Institutions of the SDSS Collaboration, including Caltech, The Carnegie Institution for Science, Chilean National Time Allocation Committee (CNTAC) ratified researchers, The Flatiron Institute, the Gotham Participation Group, Harvard University, Heidelberg University, The Johns Hopkins University, École polytechnique fédérale de Lausanne (EPFL), Leibniz-Institut für Astrophysik Potsdam (AIP), Max-Planck-Institut für Astronomie (MPIA Heidelberg), Max-Planck-Institut für Extraterrestrische Physik (MPE), Nanjing University, National Astronomical Observatories of China (NAOC), New Mexico State University, The Ohio State University, Pennsylvania State University, Smithsonian Astrophysical Observatory, Space Telescope Science Institute (STScI), the Stellar Astrophysics Participation Group, Universidad Nacional Autónoma de México, University of Arizona, University of Colorado Boulder, University of Illinois at Urbana-Champaign, University of Toronto, University of Utah, University of Virginia, Yale University, and Yunnan University.

This publication makes use of data products from the Near-Earth Object Wide-field Infrared Survey Explorer (NEOWISE), which is a joint project of the Jet Propulsion Laboratory/California Institute of Technology and the University of California Los Angeles. NEOWISE is funded by the National Aeronautics and Space Administration.

This paper includes data collected with the TESS mission, obtained from the MAST data archive at the Space Telescope Science Institute (STScI). Funding for US Institutions for the TESS mission is provided by the NASA Explorer Program. STScI is operated by the Association of Universities for Research in Astronomy, Inc., under NASA contract NAS5–26555.

ASAS-SN is supported by the Gordon and Betty Moore Foundation through grants GBMF5490 and GBMF10501, by the Alfred P. Sloan Foundation through grants G-2021-14192 and G-2026-79678, and by the U.S. National Science Foundation through grant AST-2407205.

Based on observations obtained with the Samuel Oschin Telescope 48-inch and the 60-inch Telescope at the Palomar Observatory as part of the Zwicky Transient Facility project. ZTF is supported by the National Science Foundation under Grants No. AST-1440341 and AST-2034437 and a collaboration including current partners Caltech, IPAC, the Oskar Klein Center at Stockholm University, the University of Maryland, University of California, Berkeley , the University of Wisconsin at Milwaukee, University of Warwick, Ruhr University, Cornell University, Northwestern University and Drexel University. Operations are conducted by COO, IPAC, and UW.

\end{acknowledgments}

\bibliography{sample701}{}
\bibliographystyle{aasjournalv7}

\end{document}